\documentclass[a4paper,11pt]{article}
\pdfoutput=1

\usepackage{jheppub}
\usepackage{multirow}
\usepackage[T1]{fontenc} %
\usepackage{lmodern}
\usepackage{mathrsfs}
\usepackage{verbatim}
\usepackage{setspace}
\usepackage{hyperref}
\hypersetup{hidelinks}
\usepackage{tabularx}
\usepackage{booktabs}
\usepackage{amsmath}
\usepackage{array}
\usepackage{placeins}
\usepackage{xcolor}

\makeatletter
\def\@fpheader{}
\makeatother

\title{\boldmath
Long-lived particles from Higgs decays at multi-TeV muon colliders
}

\author[a,1]{Ye Lu\note{Corresponding authors.}}
\author[a,1]{Ying-nan Mao}
\author[a,1]{Kechen Wang}

\affiliation[a]{Department of Physics, School of Physics and Mechanics, Wuhan University of Technology,\\430070 Wuhan, Hubei, China}

\emailAdd{ye.lu@whut.edu.cn}
\emailAdd{ynmao@whut.edu.cn}
\emailAdd{kechen.wang@whut.edu.cn}

\abstract{
We investigate the sensitivity of future muon colliders to 
neutral long-lived particles (LLPs) $X$ pair-produced in 
the decays of the 125~GeV Higgs boson $h$ and a heavier scalar $H$.
Within a Higgs--singlet mixing framework, we consider the 
production of both scalars via $WW$ fusion at $\sqrt{s}=3$ and 10~TeV 
with integrated luminosities of 1 and 10~$\mathrm{ab}^{-1}$, respectively.
We estimate the geometric sensitivity by requiring three 
expected LLP decays within the fiducial tracking volume, assuming 
zero background, a unit visible branching fraction, and unit 
reconstruction and selection efficiencies.
For $m_X=10~\mathrm{GeV}$, the best sensitivity to 
$\mathrm{BR}(h\to XX)$ is achieved at proper decay lengths 
$c\tau_X$ of around 3~cm, reaching $4.1\times10^{-6}$ at 3~TeV 
and $3.0\times10^{-7}$ at 10~TeV.
Decays of the heavier scalar $H$ provide complementary 
sensitivity to LLPs with masses extending into the multi-TeV range.
For $H$ production, we express the sensitivity 
in terms of $\mathcal R_{HXX} = \sin^2\alpha\,\mathrm{BR}(H\to XX)$, where $\alpha$ 
is the Higgs--singlet mixing angle.
At $\sqrt{s}=10~\mathrm{TeV}$, the minimum values 
obtained from the scan over LLP masses and lifetimes are 
$5.1\times10^{-6}$ for $(m_H,m_X)=(5,1.6)$~TeV and 
$2.8\times10^{-5}$ for $(7,2.6)$~TeV.
}

\begin{document}

\maketitle
\raggedbottom

\section{Introduction}
\label{sec:intro}

The discovery of the Higgs boson~\cite{CMS:2012qbp,ATLAS:2012yve} established a new probe of physics beyond the Standard Model (SM).
In particular, exotic Higgs decays can reveal weakly coupled hidden sectors~\cite{Curtin:2013fra,Liu:2016zki,Liu:2017lpo}.
Approximate symmetries can suppress the couplings that govern the decays of hidden-sector particles. Small couplings or limited phase space can then lead to macroscopic decay lengths.
Searches for long-lived particles (LLPs) therefore complement prompt searches at colliders and searches at the intensity frontier~\cite{Alimena:2019zri,Lee:2018pag,Beacham:2019nyx,Antel:2023hkf}.

At the Large Hadron Collider (LHC), proposed searches for LLP pairs exploit heavy Higgs decays~\cite{Alipour-Fard:2018rbc} and off-shell SM-like Higgs exchange~\cite{Wang:2026ifw}.
Long-lived right-handed neutrinos can also be produced at hadron colliders through neutral scalars~\cite{Liu:2022ugx,Liu:2024fey} or a $B-L$ gauge boson~\cite{Liu:2023klu}.

ATLAS and CMS have searched for displaced signatures involving vertices, leptons or photons~\cite{ATLAS:2017tny,ATLAS:2020xyo,ATLAS:2020wjh,ATLAS:2022vhr,CMS:2022fut,CMS:2024trg,CMS:2024hik} as well as disappearing tracks~\cite{ATLAS:2022rme,CMS:2023mny}.
Phenomenological studies have explored displaced vertices~\cite{Bondarenko:2019tss,Helo:2013esa,Helo:2018qej,Cottin:2022gmk} and delayed electrons~\cite{Cheung:2021utb} as signatures of long-lived neutralinos and heavy neutral leptons.
At the High-Luminosity LHC (HL-LHC), displaced vertices could also reveal long-lived photophobic axion-like particles (ALPs)~\cite{Yue:2025wkn,Yue:2026dmy}.
Complementary searches at hadron colliders target heavier photophobic ALPs~\cite{Feng:2025kof,Ding:2025wvb} and other resonances coupled to $W$ bosons~\cite{Mao:2024kgx}.
FASER and proposed detectors such as MATHUSLA, CODEX-b and ANUBIS complement the main detectors in angular and lifetime coverage~\cite{Fischer:2021sqw,Feng:2017uoz,Chou:2016lxi,Curtin:2018mvb,MATHUSLA:2022sze,Gligorov:2017nwh,Bauer:2019vqk}. Proposed searches at far detectors also target lepton number violation~\cite{Mao:2023zzk}.

In addition to precision measurements of Higgs couplings~\cite{Durieux:2017rsg}, future electron--positron colliders offer opportunities to search for LLPs at the $Z$ pole and at Higgs-factory energies~\cite{Suarez:2021hpn,Blondel:2022qqo,Chrzaszcz:2021nuk,Ai:2025cpj}.
Proposed searches target displaced decays in Higgs-portal scenarios~\cite{Cheung:2019qdr,Alipour-Fard:2018lsf,Bhattacherjee:2025dlu,Cheung:2025kmc}, as well as long-lived neutralinos~\cite{Wang:2019orr}, heavy neutral leptons~\cite{Antusch:2015mia,Urquia-Calderon:2023dkf,Ovchynnikov:2023wgg,Antusch:2016vyf} and other LLP candidates~\cite{Cao:2023smj,Zhang:2024bld}.
ALP studies span displaced decays~\cite{Bauer:2018uxu,Yue:2026nme}, rare Higgs decays~\cite{Zhang:2024yqw} and production via $WW$ fusion at the Compact Linear Collider~\cite{Yue:2021iiu}.

The detector geometry affects the range of LLP lifetimes that can be probed~\cite{Schafer:2022shi}. The FADEPC studies consider dedicated far detectors~\cite{Wang:2019xvx,Tian:2022rsi}, while HECATE and LAYCAST would instrument the cavern around the main detector~\cite{Chrzaszcz:2020emg,Lu:2024fxs}.
At the proposed asymmetric $\mu^+e^-$ collider $\mu$TRISTAN~\cite{Hamada:2022mua,Hamada:2022uyn}, the boost of the Higgs boson along the beam axis motivates a forward detector for LLPs from Higgs decays~\cite{Barducci:2025kuq}.

Multi-TeV muon colliders broaden the mass reach of searches for physics beyond the SM and offer opportunities for LLP studies~\cite{Bandyopadhyay:2020otm,Asadi:2023csb,Bandyopadhyay:2024plc,Bi:2024pkk,Das:2026qwe}.
Muon collider studies have also considered ALP searches through vector-boson scattering~\cite{Inan:2022rcr} and monophoton signatures~\cite{Yue:2026oqu}.
Weak-boson fusion plays an increasingly important role in Higgs production as the collision energy rises~\cite{Costantini:2020stv,Han:2020uid}.
This process gives access to the 125~GeV SM-like Higgs boson $h$~\cite{Han:2020pif} and to a heavier scalar $H$ through Higgs--singlet mixing~\cite{Buttazzo:2018qqp}.

Studies of the Higgs sector at muon colliders have examined exotic decays of $h$ into $4b$ and $2b2\mu$ final states~\cite{Fan:2026yuh}, heavy-scalar $H$ production via vector-boson fusion followed by $Zh$ decay~\cite{Li:2025tng}, and Higgs-pair production~\cite{Phan:2026bil}.
In a singlet extension of the type-I seesaw model, Ref.~\cite{Yang:2025jxc} considered Higgs production via vector-boson fusion followed by $h\to NN$ or $H\to NN$ at $\sqrt{s}=3$ and 10~TeV. The analysis targeted lepton number violation through same-sign dimuons and jets from the decays of the heavy neutral leptons $N$.

We study how the mass and proper lifetime of a neutral LLP $X$ affect its probability of decaying inside the tracker.
The decay $h\to XX$ requires $m_X<m_h/2$. We use $m_X=10~\mathrm{GeV}$ to illustrate the sensitivity to rare decays of the 125~GeV Higgs boson.
The decay of a heavier scalar $H$ gives access to TeV-scale LLPs and allows us to study how the parent mass affects the LLP boost.

We adopt a Higgs--singlet mixing framework~\cite{OConnell:2006rsp,Schabinger:2005ei} and denote the mixing angle by $\alpha$. Precision measurements of Higgs couplings provide an independent probe of scalar mixing~\cite{DiLuzio:2017tfn,DiMicco:2019ngk,CEPCStudyGroup:2018ghi,Accettura:2023ked,Dawson:2021jcl,Carmona:2020uqx}.
The LLP $X$ is distinct from the scalar singlet, and we leave its visible decay modes unspecified. We consider $WW$ fusion at $\sqrt{s}=3$ and 10~TeV, using the same fiducial tracking volume for both channels and energies. 
We determine the geometric reach in $\mathrm{BR}(h\to XX)$ and $\sin^2\alpha\,\mathrm{BR}(H\to XX)$ as a function of the proper decay length $c\tau_X$. At tree level, $\sin^2\alpha$ is the ratio of the $WW$-fusion cross section for $H$ to that for a hypothetical SM Higgs boson of the same mass.
Finally, we examine how the total width of $H$ and perturbative unitarity constrain the interpretation of the heavy-scalar results.

This paper is organized as follows. Sec.~\ref{sec:Model} describes the theoretical framework. Sec.~\ref{sec:Analysis} outlines the analysis strategy for the signal processes. Sec.~\ref{sec:Results} presents the main results, followed by conclusions in Sec.~\ref{sec:Conclusions}. Appendix~\ref{app:lhc_constraints} discusses external collider comparisons, and Appendix~\ref{app:heavy_consistency} details the theoretical consistency checks for the heavy-scalar benchmarks.

\section{Model setup}
\label{sec:Model}

We extend the SM Higgs sector by a real gauge-singlet scalar $S$ that mixes with the neutral CP-even component of the Higgs doublet $\Phi$~\cite{Gao:2019tio,Gao:2021one}. We illustrate this mixing with the portal interaction
\begin{equation}
V(\Phi,S)
\supset
V_{\Phi}(\Phi)+V_S(S)
+\frac{1}{2}\, \lambda_{\Phi S}
\left(\Phi^\dagger\Phi\right)S^2 ~.
\label{eq:scalar_potential}
\end{equation}
In unitary gauge, we expand the fields about their vacuum expectation values,
\begin{equation}
\Phi=
\frac{1}{\sqrt{2}}
\begin{pmatrix}
0\\
v_\Phi+\phi
\end{pmatrix},
\qquad
S=v_S+s ,
\end{equation}
where $v_\Phi\simeq246~\mathrm{GeV}$. With the portal term in Eq.~\eqref{eq:scalar_potential} as the source of mixing, the mass-squared matrix in the $(\phi,s)$ basis is
\begin{equation}
\mathcal{M}^2=
\begin{pmatrix}
m_\phi^2 & \lambda_{\Phi S}\,v_\Phi\, v_S\\
\lambda_{\Phi S}\,v_\Phi\, v_S & m_s^2
\end{pmatrix}.
\label{eq:scalar_mass_matrix}
\end{equation}
Here $m_\phi^2$ and $m_s^2$ are the diagonal entries before mixing. The rotation to the mass eigenstates defines the mixing angle $\alpha$,
\begin{equation}
\begin{pmatrix}
h\\
H
\end{pmatrix}
=
\begin{pmatrix}
\cos\alpha & \sin\alpha\\
-\sin\alpha & \cos\alpha
\end{pmatrix}
\begin{pmatrix}
\phi\\
s
\end{pmatrix},
\label{eq:scalar_mixing}
\end{equation}
where $h$ is the predominantly doublet-like 125~GeV Higgs boson and $H$ is the heavier, predominantly singlet-like scalar. For $|\lambda_{\Phi S}v_\Phi v_S|\ll |m_s^2-m_\phi^2|$,
\begin{equation}
|\sin\alpha|
\simeq
\frac{|\lambda_{\Phi S}\,v_\Phi\, v_S|}
{|m_s^2-m_\phi^2|}.
\label{eq:small_mixing}
\end{equation}

At tree level, only the doublet component couples to $W$ and $Z$ bosons. By Eq.~\eqref{eq:scalar_mixing}, the $hVV$ and $HVV$ couplings relative to the SM Higgs coupling are therefore $\cos\alpha$ and $-\sin\alpha$, respectively, for $V=W,Z$.

The neutral LLP $X$ is distinct from $S$. Following Refs.~\cite{Wang:2019xvx,Lu:2024fxs}, we treat the LLP mass $m_X$, the proper decay length $c\tau_X$ and the branching fractions $\mathrm{BR}(h\to XX)$ and $\mathrm{BR}(H\to XX)$ as independent phenomenological inputs. We do not fix these inputs through the mixing angle $\alpha$.

This separation of production and decay is motivated by singlet-assisted seesaw models, in which Higgs-mediated heavy-neutrino production need not depend on active--sterile mixing~\cite{Gao:2019tio,Gao:2021one}. Constraints on light Higgs-portal scalars~\cite{Krnjaic:2015mbs,Boiarska:2019jym} depend on specific production and decay couplings and hence do not apply universally to $X$.

We assume that $X$ leaves no prompt charged track. In an on-shell two-body decay of a spin-zero parent, the masses fix the daughter momentum magnitude in the parent rest frame, and the angular distribution is isotropic after summing over final-state spins. At fixed parent four-momentum, masses and $c\tau_X$, the single-LLP decay probability in the fiducial volume is therefore independent of the spin of $X$. This argument does not extend to decay rates, visible decay distributions, finite-width effects or reconstruction efficiencies.

\begin{figure}[htbp]
\centering
\includegraphics[width=.4\textwidth]{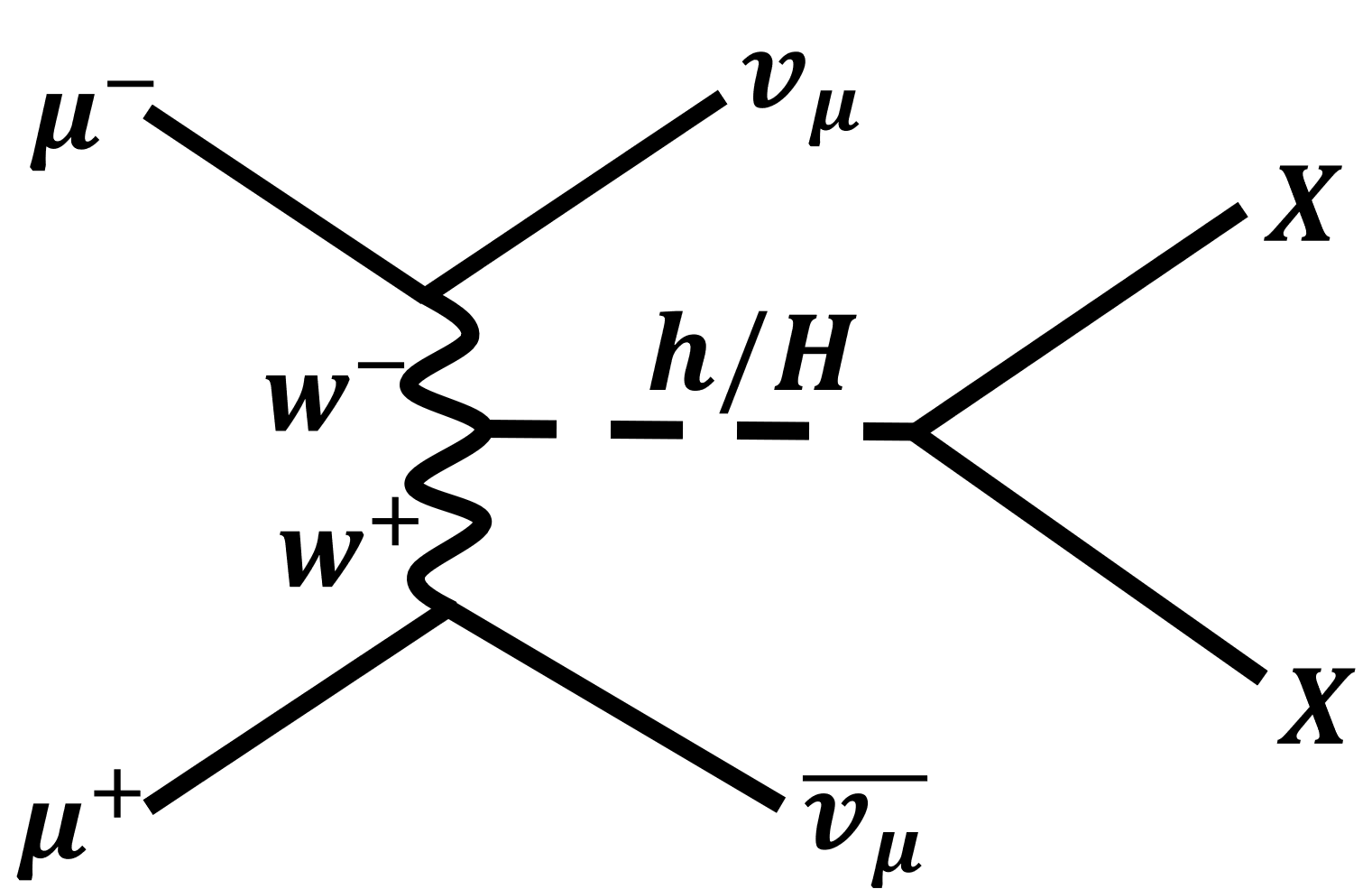}
\caption{$WW$ fusion followed by $h/H\to XX$ at a muon collider.}
\label{fig:feiman-fig}
\end{figure}

For the signal in Fig.~\ref{fig:feiman-fig}, we use \texttt{MadGraph5\_aMC@NLO}~\cite{Alwall:2014hca} to calculate the leading-order $WW$-fusion cross sections for $\mu^+\mu^-\to\nu_\mu\bar\nu_\mu h$ and $\mu^+\mu^-\to\nu_\mu\bar\nu_\mu H$ at $\sqrt{s}=3$ and 10~TeV. 
For the SM-like Higgs boson $h$, we use the SM $WW$-fusion cross sections of 0.49 and 0.84~pb at $\sqrt{s}=3$ and 10~TeV, respectively. These values are consistent with Ref.~\cite{Han:2020pif}.
For $H$, we utilize unpolarized, fixed-energy muon beams and a Universal FeynRules Output (UFO)~\cite{Degrande:2011ua} implementation of the Higgs--singlet mixing model~\cite{Gao:2021one}. At fixed $m_H$ and $\sqrt{s}$, the production cross section $\sigma_H$ scales as $\sin^2\alpha$. The factorized signal cross section $\sigma_H\,\mathrm{BR}(H\to XX)$ is thus proportional to the rate parameter
\begin{equation}
\mathcal R_{HXX}\equiv \sin^2\alpha\,\mathrm{BR}(H\to XX).
\label{eq:rate_parameter}
\end{equation}

We choose $\sin\alpha_{\rm ref}=0.1$ to normalize $H$ production. This choice does not fix the mixing angle in the rate scan.
For $h$, we use the SM cross sections quoted above, neglecting the $1\%$ reduction that mixing would induce at the reference angle ($\cos^2\alpha_{\rm ref}=0.99$).
We define $\sigma_{\mathrm{ref}}$ as the reference signal cross section for $\mu^+\mu^-\to\nu_\mu\bar\nu_\mu H\to\nu_\mu\bar\nu_\mu XX$ at $\mathcal R_{HXX}=10^{-4}$.
Within the on-shell factorization approximation, the signal cross section at fixed $m_H$ and $\sqrt{s}$ scales linearly with $\mathcal R_{HXX}$,
\begin{equation}
\sigma_{\mathrm{sig}}=\sigma_{\mathrm{ref}}\,\frac{\mathcal R_{HXX}}{10^{-4}}.
\label{eq:signal_cross_section}
\end{equation}

\begin{figure}[htbp]
\centering
\includegraphics[width=.8\textwidth]{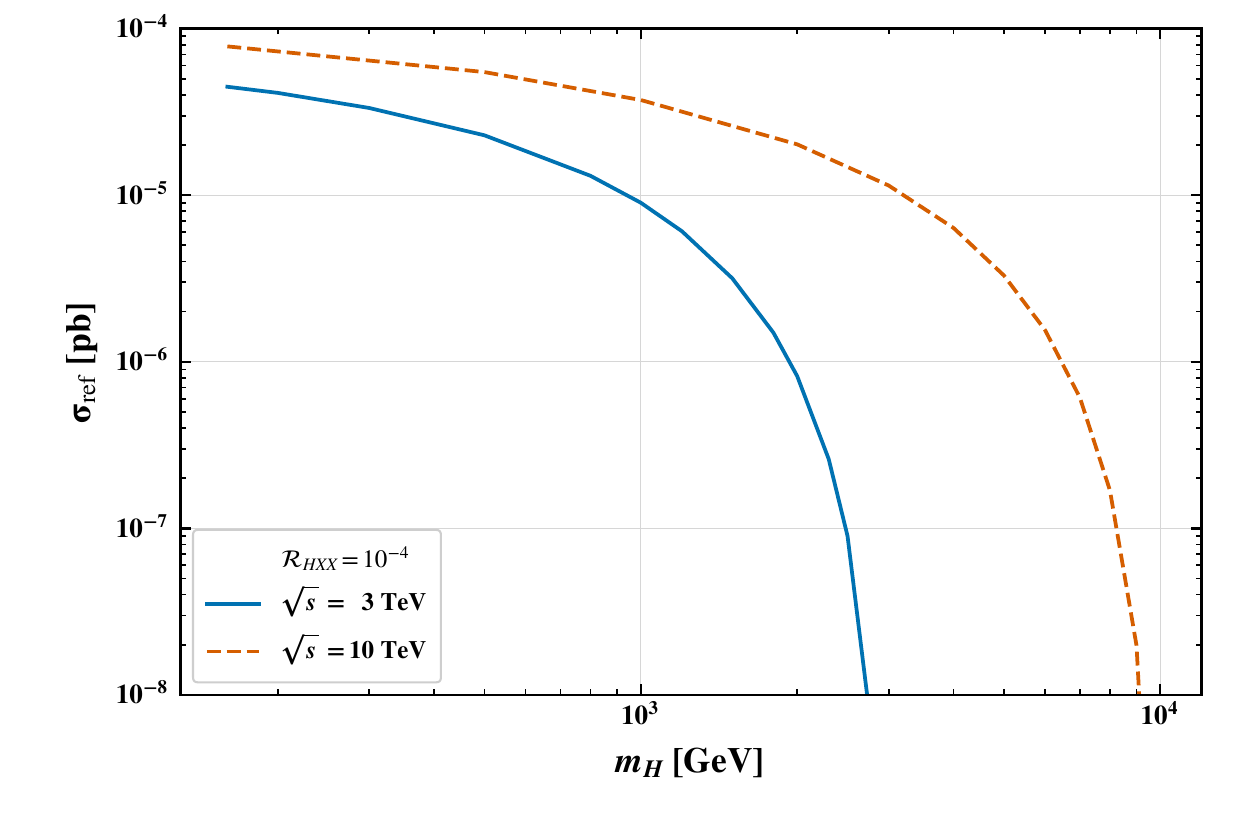}
\caption{Reference signal cross section $\sigma_{\mathrm{ref}}$ for $H\to XX$ via $WW$ fusion at $\sqrt{s}=3$~TeV (solid blue) and 10~TeV (dashed orange), as a function of $m_H$. The reference rate is defined at $\mathcal R_{HXX}=10^{-4}$.}
\label{fig:HXX-sigma}
\end{figure}

Fig.~\ref{fig:HXX-sigma} shows $\sigma_{\mathrm{ref}}$ as a function of $m_H$ at $\sqrt{s}=3$ and 10~TeV.
At a given collider energy, the cross section decreases with increasing $m_H$ owing to the falling effective $WW$ luminosity and the shrinking phase space.
Increasing the collider energy enhances the production rate at fixed $m_H$ and extends the kinematic reach to heavier scalars.

The mixing that enables $H$ production also induces $H\to WW$ and $H\to ZZ$. Their combined partial width $\Gamma_{VV}\equiv\Gamma(H\to WW)+\Gamma(H\to ZZ)$ sets a lower bound on the total width. To isolate the mixing dependence, we define $A_{VV}(m_H)$ as the ratio of this partial width to the Higgs mass for a hypothetical SM Higgs boson of mass $m_H$. At tree level we then obtain~\cite{Djouadi:2005gi}
\begin{equation}
\frac{\Gamma_{VV}}{m_H}
=\sin^2\alpha\,A_{VV}(m_H)
\simeq \frac{3m_H^2\,\sin^2\alpha}{32\pi v_\Phi^2}.
\label{eq:vv_width}
\end{equation}
The last expression in Eq.~\eqref{eq:vv_width} holds for $m_H\gg m_W,m_Z$. At fixed mixing, $\Gamma_{VV}/m_H$ thus grows quadratically with $m_H$, so a multi-TeV scalar need not be narrow. For the width constraint in Sec.~\ref{sec:heavy_results}, we retain the finite $W$ and $Z$ masses as in Eq.~\eqref{eq:vv_width_finite}. Appendix~\ref{app:heavy_consistency} discusses the limitations of this constraint and the additional requirements from perturbative unitarity~\cite{Logan:2022,Lewis:2024yvj}.

\section{Analysis}
\label{sec:Analysis}

\subsection[Detector geometry and signal simulation]{Detector geometry and signal simulation}

We estimate the number of neutral LLPs that decay inside the tracker by combining the production rates in Sec.~\ref{sec:Model} with the decay probabilities along simulated LLP trajectories.
For $\sqrt{s}=3$ and 10~TeV, we assume integrated luminosities of $L=1$ and $10~\mathrm{ab}^{-1}$, respectively~\cite{Delahaye:2019omf}.

\begin{figure}[!htbp]
\centering
\includegraphics[width=.8\textwidth]{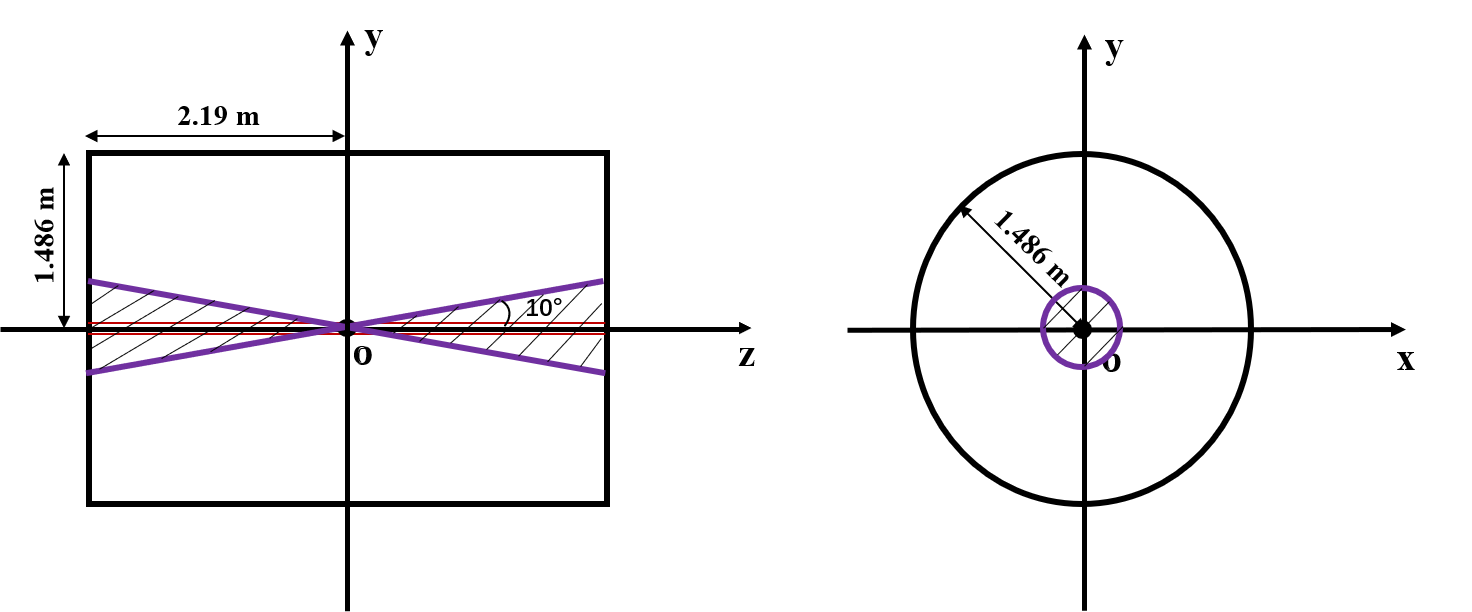}
\caption{Longitudinal (left) and transverse (right) views of the reference tracker. In the longitudinal view, the red lines mark the beam pipe and the purple lines delimit the excluded region around the beam axis (hatched).}
\label{fig:track-detector}
\end{figure}

To isolate the effect of LLP kinematics on the decay probability, we use the same cylindrical tracker at both energies (Fig.~\ref{fig:track-detector}).
With the interaction point at the origin and the beam along the $z$ axis, the fiducial volume extends from the beam-pipe radius $R_1=22~\mathrm{mm}$ to $R_2=1.486~\mathrm{m}$ and has a half-length $Z=2.19~\mathrm{m}$~\cite{Aime:2022flm,MuonCollider:2022ded,Accettura:2023ked,InternationalMuonCollider:2025sys,MuonCollider:2022glg}.
Conical nozzles shield the detector from beam-induced background (BIB) generated by muon decays along the beam line. We account for the resulting loss of forward coverage by restricting the LLP polar angle to $10^\circ<\theta<170^\circ$~\cite{Mokhov:2011zzd,Mokhov:2014hza,DiBenedetto:2018cpy,Bartosik:2019dzq,Accettura:2023ked}.

The angular cut alone does not determine the residual background.
In dedicated LLP detectors, for example, the location of the decay volume determines the angular coverage~\cite{Curtin:2018mvb,Chrzaszcz:2020emg,Lu:2024fxs,Bhattacherjee:2025gwo}, while shielding can suppress backgrounds~\cite{Bhattacherjee:2026fvk}.
At a muon collider, the timing cuts used to suppress BIB can reduce signal efficiency, as shown for charged LLPs~\cite{Littmann:2025ndn}.

For our neutral LLP search, we assume zero background and do not simulate detector response, timing cuts or BIB rejection.
At 10~TeV the common tracker serves only as a reference geometry. Predicting the displaced-vertex efficiency and residual background would require a dedicated study with a specific detector design, such as MAIA~\cite{MAIA:2025hzm} or MUSIC~\cite{Andreetto:2025mrd}.

We next determine the expected yield and kinematic distributions of the signal LLPs. Each exotic Higgs decay produces a pair of LLPs, giving an expected yield of
\begin{equation}
N_X^{\mathrm{prod}}=2L
\begin{cases}
\sigma_{WW}\,\mathrm{BR}(h\to XX), & \text{for }h\to XX,\\[2pt]
\sigma_{\mathrm{sig}}, & \text{for }H\to XX,
\end{cases}
\label{eqn:produced_llps}
\end{equation}
where $\sigma_{WW}$ is the SM $WW$-fusion production cross section for $h$.
For $H$, we evaluate $\sigma_{\mathrm{sig}}$ at the chosen $\mathcal R_{HXX}$ using Eq.~\eqref{eq:signal_cross_section}, which already accounts for both mixing and decay.

We simulate $h\to XX$ with \texttt{PYTHIA~8}~\cite{Sjostrand:2014zea}, using a generator-level selection to approximate the kinematics of $WW$-fusion production. We force $h$ to decay into two identical neutral scalars with $m_X=10~\mathrm{GeV}$ and keep them stable in the event record.

For $H$, we use \texttt{MadGraph5\_aMC@NLO}~\cite{Alwall:2014hca} samples of $\mu^+\mu^-\to\nu_\mu\bar\nu_\mu H$ in which $H$ decays into two neutral Majorana fermions. We use these fermions only to model the two-body kinematics of $H\to XX$.
In both channels we use the four-momenta in the HepMC2 event records~\cite{Dobbs:2001ck} only to determine the LLP directions and boosts. We vary the lifetime and branching fractions independently, as described in Sec.~\ref{sec:Model}.

\subsection[Decay probability and sensitivity criterion]{Decay probability and sensitivity criterion}
For each simulated LLP $i$, the mean decay length in the laboratory is $\lambda_i=\beta_i\gamma_i c\tau_X$~\cite{Alimena:2019zri}.
If its trajectory enters and leaves the fiducial volume at distances $D_i^{(1)}$ and $D_i^{(2)}$ from the interaction point, the probability of decay inside the volume is~\cite{Wang:2019xvx,Tian:2022rsi,Lu:2024fxs}
\begin{equation}
\label{eqn:individual_decayProb}
P_i=\exp\!\left(-\frac{D_i^{(1)}}{\lambda_i}\right)
    -\exp\!\left(-\frac{D_i^{(2)}}{\lambda_i}\right).
\end{equation}
We follow the trajectory in 1~mm steps, taking the first point inside the volume and the first subsequent point outside it as the entry and exit points.
We set $P_i=0$ if the trajectory fails the angular cut or misses the volume.
The average probability per LLP is
\begin{equation}
\label{eqn:average_decay_prob}
P=\frac{1}{N^{\text{MC}}_{\text{LLP}}}\sum_{i=1}^{N^{\text{MC}}_{\text{LLP}}} P_i\,,
\end{equation}
where $N^{\text{MC}}_{\text{LLP}}$ counts all LLPs in the selected Monte Carlo (MC) sample, including those outside the acceptance.

\begin{figure}[!htbp]
\centering
\includegraphics[width=.8\textwidth]{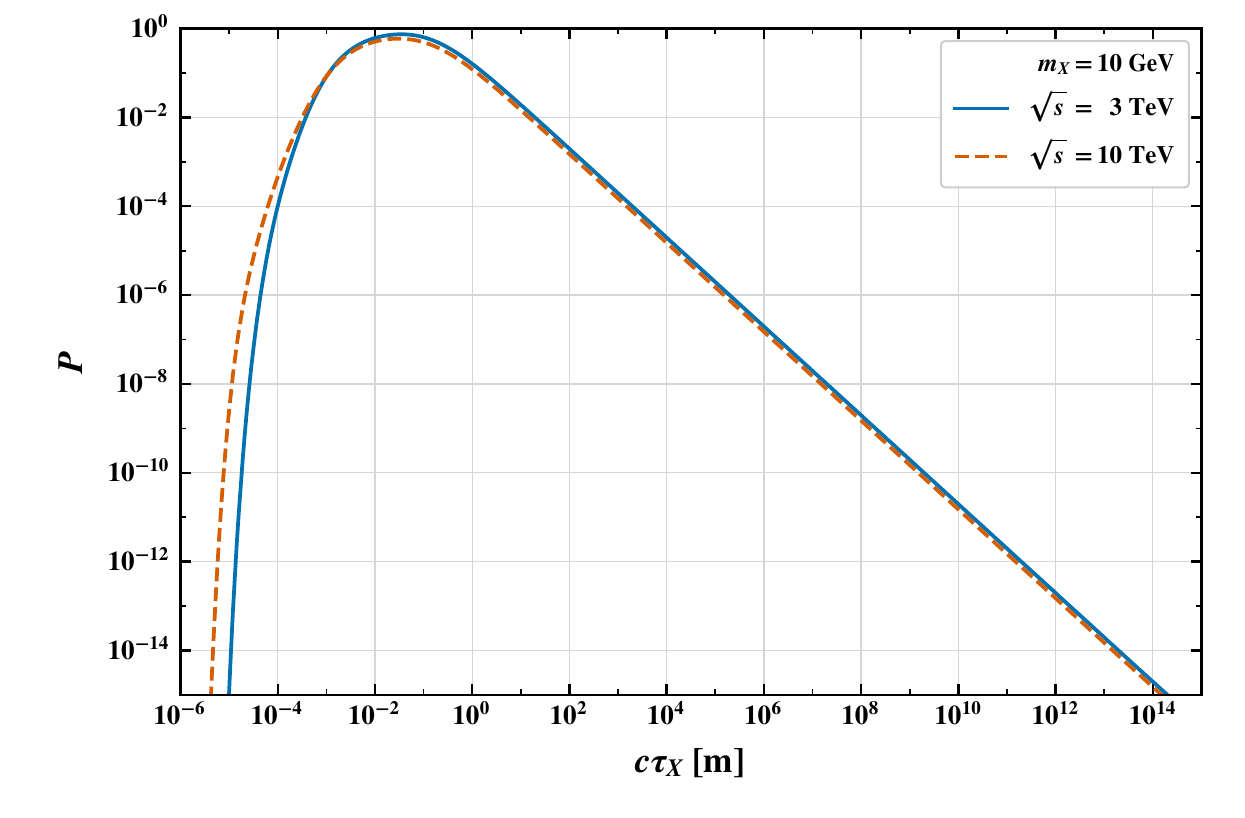}
\caption{Average decay probability $P$ inside the tracker versus $c\tau_X$ for the SM-like Higgs decay $h\to XX$ with $m_X=10~\mathrm{GeV}$. The curves correspond to $\sqrt{s}=3$~TeV (solid blue) and 10~TeV (dashed orange).}
\label{fig:125hXX-P}
\end{figure}

The peak in Fig.~\ref{fig:125hXX-P} reflects the finite size of the tracker. At short lifetimes most LLPs decay before reaching it, while at long lifetimes most decay beyond it.
For $\lambda_i\gg D_i^{(2)}$, Eq.~\eqref{eqn:individual_decayProb} reduces to
\begin{equation}
P_i\simeq\frac{D_i^{(2)}-D_i^{(1)}}{\beta_i\gamma_i c\tau_X}.
\label{eqn:long_lifetime}
\end{equation}
Thus $P$ falls as $1/(c\tau_X)$ at long lifetimes. Its normalization depends on the angular acceptance, the path lengths inside the tracker and the LLP boosts.

\begin{figure}[!htbp]
\centering
\includegraphics[width=\textwidth]{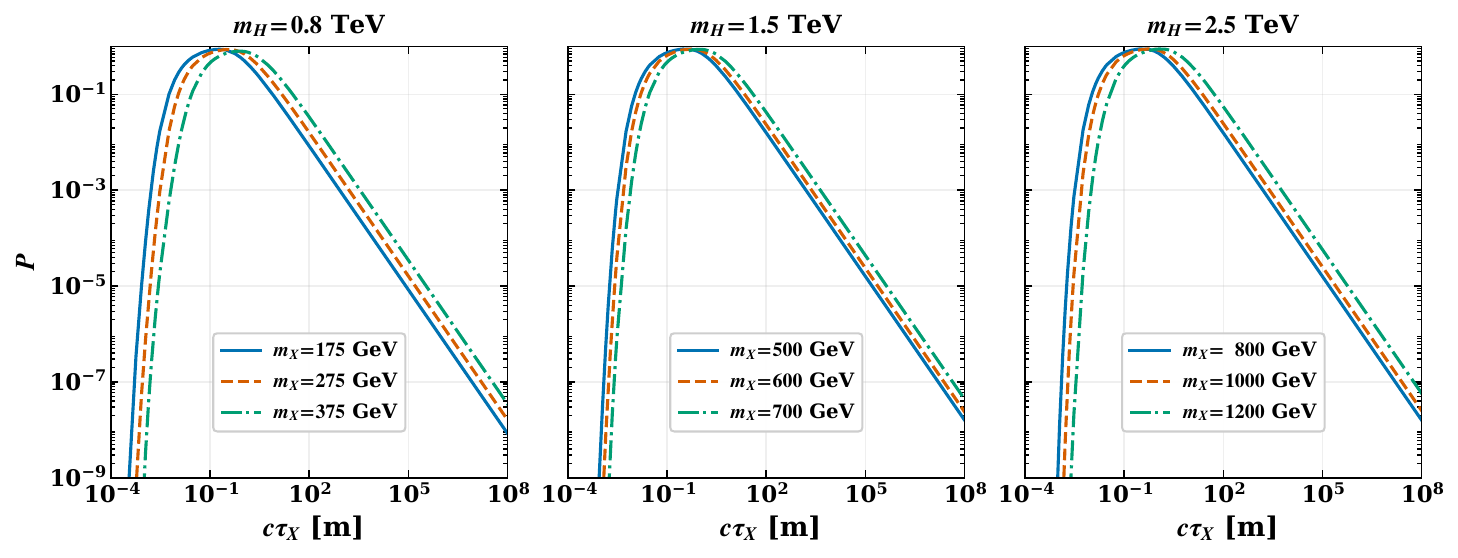}
\caption{Average decay probability $P$ inside the tracker versus $c\tau_X$ for LLPs from the heavy Higgs decay $H\to XX$ at $\sqrt{s}=3$~TeV. From left to right, $m_H=0.8$, 1.5 and 2.5~TeV. The curves in each panel show the dependence on $m_X$.}
\label{fig:HXX3-P}
\end{figure}

\begin{figure}[!htbp]
\centering
\includegraphics[width=\textwidth]{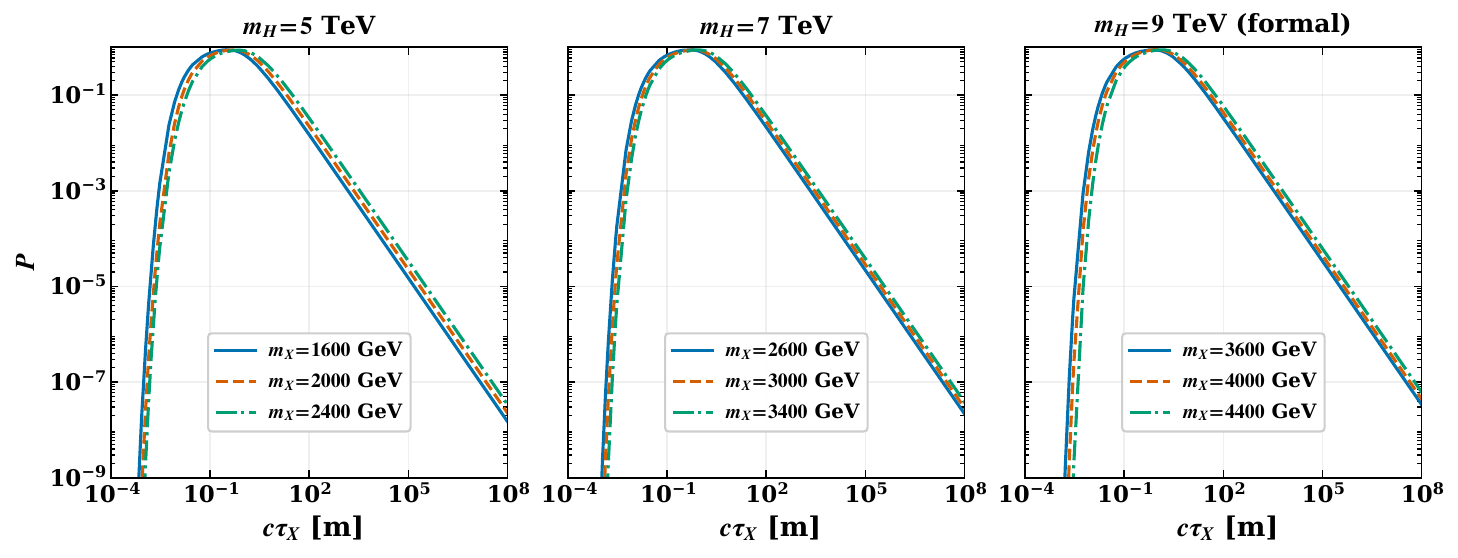}
\caption{Average decay probability $P$ inside the tracker versus $c\tau_X$ for LLPs from the heavy Higgs decay $H\to XX$ at $\sqrt{s}=10$~TeV. The panels show $m_H=5$, 7 and 9~TeV from left to right. The 9~TeV curves are formal references only.}
\label{fig:HXX10-P}
\end{figure}

Figs.~\ref{fig:HXX3-P} and~\ref{fig:HXX10-P} show how the masses of $H$ and $X$ affect the lifetime dependence of $P$.
At fixed $m_H$, increasing $m_X$ reduces the LLP boost in the $H$ rest frame. The peak of $P$ therefore tends to shift towards longer proper lifetimes, with the size of the shift depending on the motion of $H$ in the laboratory.

Combining the LLP production yield with the average fiducial decay probability, we obtain the expected number of observable LLP decays,
\begin{equation}
\label{eqn:NS-LLP}
N_X^{\mathrm{obs}}
=N_X^{\mathrm{prod}}\,P\,\mathrm{BR}(X\to\mathrm{visible})\,\epsilon_{\mathrm{rec}}\,.
\end{equation}
Here $\mathrm{BR}(X\to\mathrm{visible})$ is the fraction of $X$ decays into the visible final states targeted by a search, and $\epsilon_{\mathrm{rec}}$ is the average reconstruction and selection efficiency for such decays inside the fiducial volume.
We set both factors to unity to isolate the geometric reach.

For a Poisson counting experiment with zero observed events and known zero background, the one-sided upper limit on the mean signal yield at the 95\% confidence level (CL) satisfies
\[
\exp(-N_{\mathrm{sig}}^{95})=0.05,\qquad
N_{\mathrm{sig}}^{95}=-\ln(0.05)\simeq2.996.
\]
Motivated by this result, we determine the reach in $\mathrm{BR}(h\to XX)$ and $\mathcal R_{HXX}$ for $P>0$ by requiring three expected observable LLP decays, $N_X^{\mathrm{obs}}=3$.

Because a single event can yield two displaced vertices, this criterion does not give an event-level 95\% CL upper limit.
Such a limit would require the probabilities of reconstructing one or two vertices per event, accounting for correlations, together with a background model.

\section{Results}
\label{sec:Results}

We obtain the reach in $\mathrm{BR}(h\to XX)$ and $\mathcal R_{HXX}$ by setting $N_X^{\mathrm{obs}}=3$ in Eq.~\eqref{eqn:NS-LLP}.
We quote minima over the sampled masses and proper decay lengths without interpolation.

\subsection{\texorpdfstring{$h \to XX$}{h to XX}}

\begin{figure}[!htbp]
\centering
\includegraphics[width=.8\textwidth]{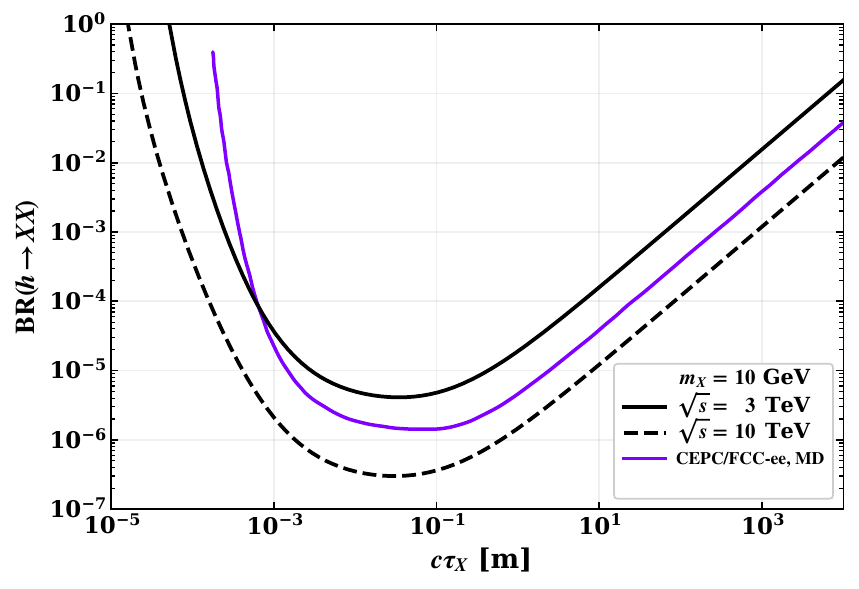}
\caption{Geometric reach in $\mathrm{BR}(h\to XX)$ as a function of the proper decay length $c\tau_X$ for $m_X=10~\mathrm{GeV}$ at 3~TeV (solid black) and 10~TeV (dashed black) muon colliders. The purple curve shows the corresponding projection for the CEPC/FCC-ee main detector at $\sqrt{s}=240~\mathrm{GeV}$ with an integrated luminosity of $5.6~\mathrm{ab}^{-1}$~\cite{Lu:2024fxs}.}
\label{fig:125hXX-limit}
\end{figure}

For $m_X=10~\mathrm{GeV}$, the sensitivity to $h\to XX$ is greatest near $c\tau_X=3~\mathrm{cm}$ at both collider energies (Fig.~\ref{fig:125hXX-limit}).
At $\sqrt{s}=3$~TeV, the minimum branching fraction is $4.11\times10^{-6}$ at $c\tau_X=3.44~\mathrm{cm}$.
At $\sqrt{s}=10$~TeV, it falls to $3.00\times10^{-7}$ at $c\tau_X=3.00~\mathrm{cm}$.

With the assumed integrated luminosities, the expected Higgs yield from $WW$ fusion at $\sqrt{s}=10$~TeV is about 17 times that at 3~TeV. Although the maximum fiducial decay probability decreases from 0.745 to 0.594 (Fig.~\ref{fig:125hXX-P}), the larger Higgs yield more than compensates for this reduction. Consequently, the minimum branching fraction, which scales as $1/(L\sigma_{WW}P_{\max})$, decreases by a factor of 13.7.

Over the range of $c\tau_X$ common to the three projections in Fig.~\ref{fig:125hXX-limit}, the 10~TeV muon collider probes the smallest branching fractions.
The CEPC/FCC-ee projection uses the main detector of Ref.~\cite{Lu:2024fxs}, at $\sqrt{s}=240~\mathrm{GeV}$ and $L=5.6~\mathrm{ab}^{-1}$, with the same three-expected-decay criterion and unit visible branching fraction and efficiency. The comparison is specific to the respective reference geometries and assumed Higgs yields.
At future electron--positron colliders~\cite{CEPCStudyGroup:2025kmw,FCC:2018evy,FCC:2025lpp}, dedicated detectors such as FADEPC, HECATE and LAYCAST could extend the sensitivity to longer lifetimes~\cite{Wang:2019xvx,Chrzaszcz:2020emg,Lu:2024fxs}.

Existing LHC searches constrain exotic Higgs decays into LLPs for specific masses and decay modes. We discuss representative ATLAS limits and their applicability to the present study in Appendix~\ref{app:lhc_constraints}.
Further constraints on specific models come from the CMS search in the endcap muon detectors~\cite{CMS:2021juv} and a scalar-portal reinterpretation of ATLAS and CMS searches~\cite{delValle:2025zvo}.

\subsection{\texorpdfstring{$H \to XX$}{H to XX}}
\label{sec:heavy_results}

\begin{figure}[!htbp]
\centering
\includegraphics[width=\textwidth]{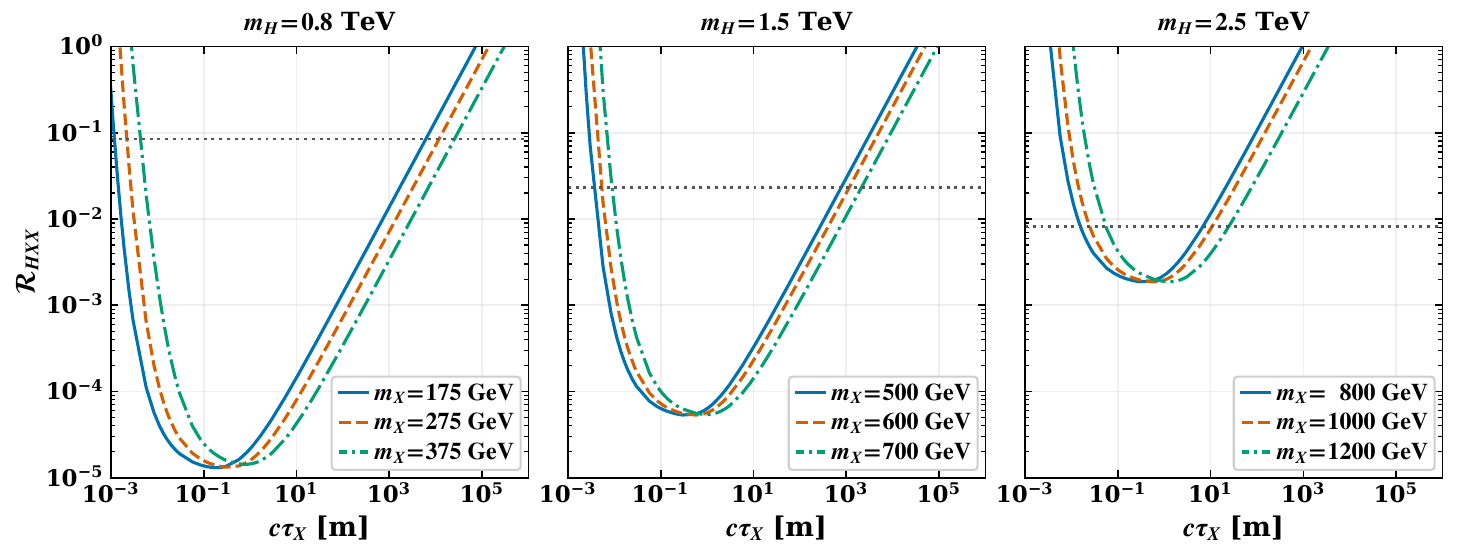}
\caption{Geometric reach in $\mathcal R_{HXX}$ for $H\to XX$ at $\sqrt{s}=3$~TeV.
The dotted line in each panel shows the upper bound on $\mathcal R_{HXX}$ implied by $\Gamma_H/m_H\leq0.1$ [Eq.~\eqref{eq:nwa_rate_bound}].
The panels correspond to $m_H=0.8$, 1.5 and 2.5~TeV from left to right.}
\label{fig:HXX3-limit}
\end{figure}

\begin{figure}[!htbp]
\centering
\includegraphics[width=\textwidth]{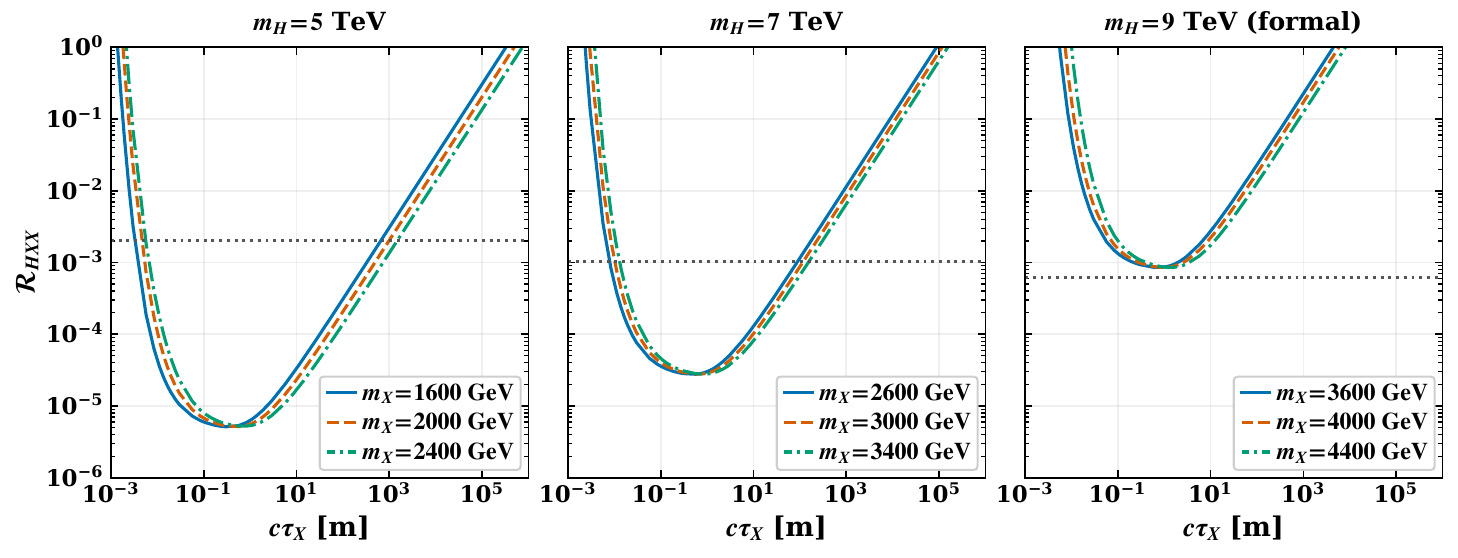}
\caption{Geometric reach in $\mathcal R_{HXX}$ for $H\to XX$ at $\sqrt{s}=10$~TeV.
The dotted lines show the upper bounds implied by $\Gamma_H/m_H\leq0.1$ [Eq.~\eqref{eq:nwa_rate_bound}].
For $m_H=9$~TeV (right), all curves lie above the bound and serve only as formal reference projections.}
\label{fig:HXX10-limit}
\end{figure}

Figs.~\ref{fig:HXX3-limit} and~\ref{fig:HXX10-limit} show the reach in $\mathcal R_{HXX}$ as a function of $c\tau_X$ for $H$ production at $\sqrt{s}=3$ and 10~TeV, respectively.
Table~\ref{tab:heavy-reach} lists the smallest required value, $\mathcal R_{\min}$, for each $m_H$.

At fixed collider energy, the loss of sensitivity at larger $m_H$ is driven primarily by the falling production cross section.
At $\sqrt{s}=3$~TeV, for example, increasing $m_H$ from 0.8 to 2.5~TeV reduces $\sigma_{\mathrm{ref}}$ by a factor of 145 (Fig.~\ref{fig:HXX-sigma}), while the largest value of $P$ among the sampled LLP masses and lifetimes changes only from 0.877 to 0.895.

At fixed $m_H$, changing $m_X$ primarily shifts the minimum along the $c\tau_X$ axis.
For $m_H=0.8~\mathrm{TeV}$, the minimum shifts from $c\tau_X=0.192$ to $0.839~\mathrm{m}$ as $m_X$ increases from 175 to 375~GeV.
This shift reflects the decrease in the LLP boost $\beta_*\gamma_*=\sqrt{m_H^2/(4m_X^2)-1}$ in the $H$ rest frame.
Although the laboratory boost also depends on the motion of $H$, a smaller $\beta\gamma$ generally favors longer $c\tau_X$ for decays inside the tracker.

At $\sqrt{s}=10$~TeV, $\mathcal R_{\min}$ rises from $5.13\times10^{-6}$ for $m_H=5$~TeV to $2.77\times10^{-5}$ for $m_H=7$~TeV.
For $m_H=7$~TeV, the $m_X=2.6$ and 3.4~TeV curves reach their minima at $c\tau_X=0.570$ and $0.839~\mathrm{m}$, respectively, yet the two minimum rates differ by less than 1\%.
For benchmarks close to the $H\to XX$ threshold, the predicted LLP boost distribution may be sensitive to finite-width effects, as discussed in Appendix~\ref{app:heavy_consistency}.

\begin{table}[htbp]
\centering
\small
\begin{tabular}{ccccc}
\toprule
$\sqrt{s}$ & $m_H$ & $m_X^{\rm best}$ & $c\tau_X^{\rm best}$ & $\mathcal R_{\min}$ \\
{[TeV]} & [TeV] & [GeV] & [m] & \\
\midrule
3 & 0.8 & 175 & 0.192 & $1.31\times10^{-5}$ \\
3 & 1.5 & 600 & 0.570 & $5.33\times10^{-5}$ \\
3 & 2.5 & 1000 & 0.570 & $1.86\times10^{-3}$ \\
10 & 5 & 1600 & 0.300 & $5.13\times10^{-6}$ \\
10 & 7 & 2600 & 0.570 & $2.77\times10^{-5}$ \\
10 & $9^{\dagger}$ & 4000 & 1.11 & $8.54\times10^{-4}$ \\
\bottomrule
\end{tabular}
\caption{Minimum $\mathcal R_{HXX}$ for each $m_H$ in Figs.~\ref{fig:HXX3-limit} and~\ref{fig:HXX10-limit}, with the sampled LLP mass and proper decay length at which it occurs.
The entry marked $\dagger$ is a formal reference projection only.}
\label{tab:heavy-reach}
\end{table}

We assess the compatibility of the reference rates with the theoretical total-width criterion $\Gamma_H/m_H\leq\epsilon$ with $\epsilon=0.1$~\cite{Lewis:2024yvj}.
As derived in Appendix~\ref{app:heavy_consistency}, the $H\to WW$ and $H\to ZZ$ partial widths then imply the necessary bound
\begin{equation}
\mathcal R_{HXX}\leq\mathcal R_{\rm width}\equiv\frac{\epsilon}{4A_{VV}(m_H)}.
\label{eq:nwa_rate_bound}
\end{equation}
This bound applies to every point on the curves in Figs.~\ref{fig:HXX3-limit} and~\ref{fig:HXX10-limit}.
For $m_H=9$~TeV, even the minimum required rate, $8.54\times10^{-4}$, exceeds the bound of $6.26\times10^{-4}$.
The minima for the other five $H$ masses lie below their respective bounds. This criterion is not a generation cut on the simulated samples and does not guarantee a 10\% accuracy of the factorized projection.
Appendix~\ref{app:heavy_consistency} discusses perturbative unitarity, the proximity of the decay threshold and production endpoint, and the effect of nonunit efficiency.

\section{Conclusions}
\label{sec:Conclusions}

We have compared the geometric reach of $\sqrt{s}=3$ and 10~TeV muon colliders for neutral LLP pairs from $h\to XX$ and $H\to XX$, with both scalars produced via $WW$ fusion.
For both channels, we require three expected LLP decays in a common fiducial tracking volume. We assume zero background, exclusively visible LLP decays and unit reconstruction and selection efficiency within this volume.

The large yield of $h$ allows us to probe small exotic branching fractions.
For $m_X=10~\mathrm{GeV}$, the sensitivity peaks near $c\tau_X=3~\mathrm{cm}$ at both energies.
The minimum $\mathrm{BR}(h\to XX)$ falls from $4.11\times10^{-6}$ at $\sqrt{s}=3$~TeV to $3.00\times10^{-7}$ at $\sqrt{s}=10$~TeV.
The increase in Higgs yield more than compensates for the lower peak probability of decay inside the tracker at $\sqrt{s}=10$~TeV.

The $H\to XX$ channel extends the search to TeV-scale LLPs.
At $\sqrt{s}=10$~TeV, 
the approximate minimum values of $\mathcal R_{HXX}$ are $5.1\times10^{-6}$ for $(m_H,m_X)=(5,1.6)~\mathrm{TeV}$ and $2.8\times10^{-5}$ for $(7,2.6)~\mathrm{TeV}$.
The corresponding proper decay lengths are 0.30 and 0.57~m.
At fixed collider energy, the falling production cross section drives the loss of sensitivity at larger $m_H$, while changes in the LLP boost shift the lifetime at which the sensitivity peaks.

The heavy-scalar results illustrate the potential of multi-TeV muon colliders to probe LLPs with masses extending into the TeV range within the adopted factorized framework.
For $m_H=9$~TeV, however, the required rates exceed the upper bound implied by $\Gamma_H/m_H\leq0.1$, and the corresponding curves are therefore presented only as formal reference projections.

Future studies could investigate finite-width effects on the signal rate and LLP kinematics, particularly near the $H\to XX$ decay threshold and the kinematic limit for $H$ production. Dedicated detector simulations could further assess the displaced-vertex reconstruction efficiency and the residual beam-induced background~\cite{InternationalMuonCollider:2025sys,Alimena:2019zri}, and compare the performance of selections requiring at least one displaced vertex with those requiring two.

Our geometric projections provide a benchmark for future searches at muon colliders, from rare decays of the 125~GeV Higgs boson to the production of TeV-scale LLPs through heavier scalars.

\begin{acknowledgments}
We thank Qianxi Li and Zeren Simon Wang for helpful discussions.
Y.L. and K.W. are supported by the Excellent Young Talents Program of the Wuhan University of Technology under Grants No. 40122102 and No. 40122103, and the research program of the Wuhan University of Technology under Grant No. 104972025KFYjc0101.
Y.N.M. is supported by the National Natural Science Foundation of China under Grant No. 12205227 and the Fundamental Research Funds for the Central
Universities under Grant No. 104972026KFYjc0116.
The simulation and analysis work of this article was completed with the computational cluster provided by the Theoretical Physics Group at the Department of Physics, School of Physics and Mechanics, Wuhan University of Technology.
\end{acknowledgments}

\paragraph{Note added.}
Following standard practice in high-energy physics, authors are listed in strict alphabetical order by surname.
This ordering should not be interpreted as indicating any ranking of contribution, seniority, or leadership.
All authors contributed equally to this work.

\appendix

\section{External collider comparisons}
\label{app:lhc_constraints}

The three projections in Fig.~\ref{fig:125hXX-limit} assume $m_X=10~\mathrm{GeV}$.
The $\sqrt{s}=3$~TeV muon-collider curve crosses the CEPC/FCC-ee main-detector curve~\cite{Lu:2024fxs} at short $c\tau_X$.
Within the range shown, the 3~TeV muon collider probes smaller branching fractions at shorter decay lengths and the CEPC/FCC-ee main detector at longer ones.
The relative reach depends on the Higgs yield, the LLP boost distribution and the detector geometry.

Three ATLAS searches~\cite{ATLAS:2024grv,ATLAS:2022gbw,ATLAS:2018tup} for displaced hadronic decays at $\sqrt{s}=13~\mathrm{TeV}$ provide 95\% CL exclusions for specific masses, decay modes and signal-rate definitions. These limits do not directly apply to our generic $m_X=10~\mathrm{GeV}$ benchmark.
We use $h$ for the 125~GeV Higgs boson and $X$ for the LLP denoted by $s$ in the ATLAS Higgs-portal benchmarks.

The inner-detector search~\cite{ATLAS:2024grv} uses $140~\mathrm{fb}^{-1}$ of data ($37.5~\mathrm{fb}^{-1}$ for the VBF category).
In the heavy-flavour Higgs-portal benchmarks quoted here, $X$ decays exclusively to $c\bar c$ at $m_X=5~\mathrm{GeV}$ and to $b\bar b$ at $m_X=16$, 40 and $55~\mathrm{GeV}$.
ATLAS sets limits on the full cascade branching fractions.
For $m_X=5~\mathrm{GeV}$, it excludes $\mathrm{BR}(h\to XX\to 4c)>10\%$ for $2.9<c\tau_X<21~\mathrm{mm}$.
For $m_X=55~\mathrm{GeV}$, it excludes $\mathrm{BR}(h\to XX\to 4b)>1\%$ for $5.4<c\tau_X<72~\mathrm{mm}$.

In the two muon-spectrometer searches, the coupling of $X$ to each SM fermion is proportional to the corresponding Yukawa coupling, so the decay branching fractions depend on $m_X$.
Table~\ref{tab:atlas-ms} gives the excluded ranges of $c\tau_X$ for
$(\sigma/\sigma_{\mathrm{SM}})\,\mathrm{BR}(h\to XX)=0.10$,
where $\sigma/\sigma_{\mathrm{SM}}$ is the Higgs production cross section normalized to the SM prediction used in each analysis.
For SM production, this fixes $\mathrm{BR}(h\to XX)=10\%$. The branching fractions for the $X$ decays enter separately in the signal yield.

\begin{table}[htbp]
\centering
\small
\begin{tabular}{cc@{\hspace{2em}}cc}
\toprule
\multicolumn{2}{c}{$139~\mathrm{fb}^{-1}$~\cite{ATLAS:2022gbw}} &
\multicolumn{2}{c}{$36.1~\mathrm{fb}^{-1}$~\cite{ATLAS:2018tup}} \\
\cmidrule(lr){1-2}\cmidrule(lr){3-4}
$m_X$ [GeV] & Excluded $c\tau_X$ [m] &
$m_X$ [GeV] & Excluded $c\tau_X$ [m] \\
\midrule
 5 & $0.04$--$5.9$  &  5 & $0.04$--$10.8$ \\
16 & $0.12$--$36.7$ &  8 & $0.07$--$15$   \\
35 & $0.31$--$72.4$ & 15 & $0.1$--$58$    \\
55 & $0.92$--$47.6$ & 25 & $0.2$--$149$   \\
   &                & 40 & $0.3$--$221$   \\
\bottomrule
\end{tabular}
\caption{Proper decay lengths excluded at 95\% CL by the ATLAS muon-spectrometer searches for $(\sigma/\sigma_{\mathrm{SM}})\,\mathrm{BR}(h\to XX)=0.10$.
The $139~\mathrm{fb}^{-1}$ analysis requires two displaced vertices.
The $36.1~\mathrm{fb}^{-1}$ result combines the two-vertex selection with a selection requiring one displaced vertex and missing transverse momentum.}
\label{tab:atlas-ms}
\end{table}

A separate ATLAS combination of Run~1 and Run~2 searches for invisible Higgs decays gives an observed 95\% CL upper limit of $10.7\%$ on $\mathrm{BR}(h\to\mathrm{invisible})$ for SM Higgs production rates~\cite{ATLAS:2023tkt}.
To apply this limit to $h\to XX$, one must determine how the acceptance of the invisible searches varies with $c\tau_X$ for the chosen mass and decay modes of $X$.
For a broader review of ATLAS Run~2 searches for exotic Higgs decays, see Ref.~\cite{ATLAS:2024itc}.

\section{\texorpdfstring{Theoretical consistency of the heavy-scalar benchmarks}{Theoretical consistency of the heavy-scalar benchmarks}}
\label{app:heavy_consistency}

\subsection{\texorpdfstring{Partial widths and perturbative unitarity}{Partial widths and perturbative unitarity}}

All six values of $m_H$ lie above the $ZZ$ threshold.
Although we consider only $WW$ fusion in production, both $H\to WW$ and $H\to ZZ$ contribute to the total width.
With finite $W$ and $Z$ masses, the tree-level coefficient in Eq.~\eqref{eq:vv_width} is~\cite{Djouadi:2005gi}
\begin{equation}
A_{VV}(m_H)=\frac{m_H^2}{32\pi v_\Phi^2}
\left[2f(x_W)+f(x_Z)\right],\qquad
f(x)=\sqrt{1-4x}\,(1-4x+12x^2),
\label{eq:vv_width_finite}
\end{equation}
where $x_V=m_V^2/m_H^2$.
We use $v_\Phi=246~\mathrm{GeV}$, $m_W=80.379~\mathrm{GeV}$ and $m_Z=91.1876~\mathrm{GeV}$ as fixed inputs (see Ref.~\cite{ParticleDataGroup:2026mpi} for the measured masses).
For $|\sin\alpha|=0.1$, $\Gamma_{VV}/m_H$ alone reaches 0.123, 0.241 and 0.399 at $m_H=5$, 7 and $9~\mathrm{TeV}$, respectively.
All three values exceed the adopted upper bound on $\Gamma_H/m_H$.

We consider elastic $W_L^+W_L^-$ scattering in the high-energy limit, neglecting pure gauge contributions of order $g^2$, where $g$ is the weak gauge coupling.
Imposing $|\mathrm{Re}\,a_0|\leq 1/2$ on the tree-level $J=0$ partial wave gives~\cite{Logan:2022}
\begin{equation}
m_h^2\cos^2\alpha+m_H^2\sin^2\alpha\leq4\pi v_\Phi^2.
\label{eq:unitarity_single}
\end{equation}
A stronger condition follows from the coupled channels in the Higgs doublet sector.
For a renormalizable potential with $V_\Phi=-\mu_\Phi^2\Phi^\dagger\Phi+\lambda_\Phi(\Phi^\dagger\Phi)^2$ and no additional scalar mixing, Eqs.~\eqref{eq:scalar_mass_matrix} and~\eqref{eq:scalar_mixing} give
\begin{equation}
\lambda_\Phi=
\frac{m_h^2\cos^2\alpha+m_H^2\sin^2\alpha}{2v_\Phi^2}.
\label{eq:doublet_quartic}
\end{equation}
The doublet-sector bound $\lambda_\Phi\leq4\pi/3$~\cite{Logan:2022,Lewis:2024yvj} and $\mathrm{BR}(H\to XX)\leq1$ then imply
\begin{equation}
\mathcal R_{HXX}\leq \sin^2\alpha\leq u_\Phi(m_H)
\equiv\min\!\left[1,
\frac{(8\pi/3)v_\Phi^2-m_h^2}{m_H^2-m_h^2}\right].
\label{eq:unitarity_doublet}
\end{equation}

For $|\sin\alpha|=0.1$, Eq.~\eqref{eq:unitarity_doublet} gives $m_H\lesssim7.01~\mathrm{TeV}$.
Neither this mass limit nor the width ratios quoted above apply to the entire scan, since Eq.~\eqref{eq:rate_parameter} fixes only the product of the squared mixing and the branching fraction.

The doublet-sector bound is necessary for perturbative unitarity.
Channels involving $S$ or $X$ can impose stronger constraints.
A complete model analysis would also test the eigenvalues of the full scattering matrix, check that the potential is bounded from below and assess the stability of the electroweak vacuum~\cite{Dawson:2021jcl,Lewis:2024yvj}.

\subsection{\texorpdfstring{Width bound and kinematic limits}{Width bound and kinematic limits}}

To derive Eq.~\eqref{eq:nwa_rate_bound}, let $\delta_H=\Gamma_H/m_H$, $B_{VV}=\Gamma_{VV}/\Gamma_H$ and $B_{XX}=\mathrm{BR}(H\to XX)$.
Combining Eqs.~\eqref{eq:rate_parameter} and~\eqref{eq:vv_width} gives
\begin{equation}
\mathcal R_{HXX}
=\frac{\delta_H}{A_{VV}(m_H)}B_{VV}B_{XX}
\leq\frac{\delta_H}{4A_{VV}(m_H)}.
\label{eq:nwa_rate_derivation}
\end{equation}
Here $B_{VV}B_{XX}\leq (B_{VV}+B_{XX})^2/4\leq1/4$.
Imposing $\delta_H\leq\epsilon$ yields Eq.~\eqref{eq:nwa_rate_bound}, with equality only if $\delta_H=\epsilon$ and $B_{VV}=B_{XX}=1/2$.
Any additional decay mode with a nonzero branching fraction lowers the maximum rate.
For $m_H\gg m_W,m_Z$, the bound reduces to $\mathcal R_{\rm width}\simeq8\pi\epsilon v_\Phi^2/(3m_H^2)$.

For all six masses, $\mathcal R_{\rm width}<u_\Phi(m_H)$ at $\epsilon=0.1$.
Since $\mathcal R_{HXX}$ fixes only the product in Eq.~\eqref{eq:rate_parameter}, one must still check the mixing angle in a given model against Eq.~\eqref{eq:unitarity_doublet}.

At a given $\mathcal R_{HXX}$, Eq.~\eqref{eq:nwa_rate_derivation} also gives a lower bound on the total width,
\[
\Gamma_H\geq4m_H A_{VV}(m_H)\,\mathcal R_{HXX}.
\]
Even when $\Gamma_H/m_H\leq0.1$, the accuracy of the narrow-width approximation depends on how rapidly the production rate, decay phase space and acceptance vary across the resonance~\cite{Uhlemann:2008pm}.
Two relevant scales are the distance to the decay threshold, $m_H-2m_X$, and the distance to the production endpoint, $\sqrt{s}-m_H$.

For an $XX$ pair of invariant mass $M_{XX}$, the LLP momentum in the pair rest frame is $p_X^*=\frac{1}{2}\sqrt{M_{XX}^2-4m_X^2}$.
Near the decay threshold, this momentum is sensitive to variations in $M_{XX}$ across the resonance.
If $\Gamma_H$ is comparable to $m_H-2m_X$, these variations can modify the laboratory-frame boost distribution of the LLPs and, in turn, their average probability of decaying inside the tracker.
Near the production endpoint, the available production phase space can also vary rapidly across the resonance.

For $(m_H,m_X)=(2.5,1.2)$~TeV, the minimum required rate over the sampled lifetimes is $\mathcal R_{HXX}=1.88\times10^{-3}$.
The corresponding lower bound on $\Gamma_H$ is about $57~\mathrm{GeV}$, already more than half the distance to the decay threshold of $100~\mathrm{GeV}$.
For $(m_H,m_X)=(7,3.4)$~TeV, the distance to the decay threshold is $200~\mathrm{GeV}$, corresponding to only $2.9\%$ of $m_H$.
The actual width is not fixed by the signal rate.

For $m_H=9$~TeV, the minimum rate in Table~\ref{tab:heavy-reach} requires $\Gamma_H/m_H\gtrsim13.6\%$, or $\Gamma_H\gtrsim1.23~\mathrm{TeV}$.
Even this lower bound exceeds the $1~\mathrm{TeV}$ distance to the production endpoint.
These comparisons identify benchmarks for which the on-shell approximation warrants further scrutiny.
Quantifying the finite-width corrections requires a calculation within a specific model.

\subsection{\texorpdfstring{Visible decays and reconstruction efficiency}{Visible decays and reconstruction efficiency}}

We take the product $\eta=\mathrm{BR}(X\to\mathrm{visible})\,\epsilon_{\mathrm{rec}}$ in Eq.~\eqref{eqn:NS-LLP} to be constant, with $0<\eta\leq1$.
At fixed $m_H$, $m_X$ and $c\tau_X$, the rate required for three expected observable LLP decays scales as $\mathcal R_{\rm reach}(\eta)=\mathcal R_{\rm reach}(1)/\eta$.
For at least one sampled point at a given $m_H$ to satisfy the width bound, we therefore require
\[
\eta\geq\eta_{\min}\equiv\frac{\mathcal R_{\min}}{\mathcal R_{\rm width}},
\]
where $\mathcal R_{\min}$ is the minimum at $\eta=1$ in Table~\ref{tab:heavy-reach}.

\begin{table}[htbp]
\centering
\small
\begin{tabular}{ccc}
\toprule
$m_H$ [TeV] & $\mathcal R_{\rm width}$ & $\eta_{\min}$ [\%] \\
\midrule
0.8 & $8.46\times10^{-2}$ & 0.0155 \\
1.5 & $2.30\times10^{-2}$ & 0.232 \\
2.5 & $8.17\times10^{-3}$ & 22.8 \\
5 & $2.03\times10^{-3}$ & 0.253 \\
7 & $1.04\times10^{-3}$ & 2.67 \\
$9^{\dagger}$ & $6.26\times10^{-4}$ & 136 \\
\bottomrule
\end{tabular}
\caption{Upper bound on $\mathcal R_{HXX}$ for $\Gamma_H/m_H\leq0.1$ and the corresponding lower bound on $\eta$.
For the entry marked $\dagger$, $\eta_{\min}>1$, so no physical value of $\eta$ suffices.}
\label{tab:heavy-consistency}
\end{table}

Table~\ref{tab:heavy-consistency} shows that for $\eta=0.1$, at least one sampled point satisfies the rate bound for each of $m_H=0.8$, 1.5, 5 and $7~\mathrm{TeV}$.
Reducing $\eta$ to 0.01 leaves only $m_H=0.8$, 1.5 and $5~\mathrm{TeV}$.
These lower bounds on $\eta$ follow from the width criterion alone. Determining the actual efficiency requires a detector simulation for the chosen $X$ decay modes.

\bibliographystyle{JHEP}
\begingroup
\bibliography{Refs}
\endgroup
\end{document}